\documentclass[twocolumn, superscriptaddress, nofootinbib]{revtex4-2}

\usepackage{graphicx}
\usepackage{dcolumn}
\usepackage{bm}
\usepackage{lipsum}
\usepackage{amsmath}
\usepackage{gensymb}
\usepackage{float}
\usepackage{amsmath}
\usepackage{amssymb}
\usepackage{physics}

\begin{document}

\preprint{APS/123-QED}

\title{Overcoming the single-mode throughput limit in chip-based spectrometers}
\author{Karl Johnson}\email{k9johnso@ucsd.edu}
\author{Noah A. Rubin}
\author{Yeshaiahu Fainman}
\affiliation{Department of Electrical and Computer Engineering, University of California San Diego, La Jolla, CA 92093, USA}

\begin{abstract}
    Chip-based optical spectrometers have attracted significant interest, offering the potential to translate high-performance spectroscopy techniques out of the lab and into miniaturized, widely available devices. However, chip-based spectrometers utilize single-mode waveguides, and as such face strict, unyielding thermodynamic limits on the light they may collect from spatially incoherent sources. We show that in active sensing systems, this throughput limit can be overcome simply by using the integrated photonic chip to spectrally modulate the light source, instead of using the chip as a detector-coupled spectrometer (as is typically done). This simple shift from ``detector-modulated'' to ``source-modulated'' spectroscopy allows for large-area photodetectors to be used for light collection, yielding improvements of system throughput and alignment tolerance by many orders of magnitude (100$\times$ to 10000$\times$ or greater, depending on the specific situation). Furthermore, we experimentally demonstrate an extension of this concept where an image sensor is used for light detection, enabling widefield hyperspectral imaging using a single integrated photonic chip. The improvements and new capabilities unlocked by this source-modulated spectroscopy are immediately applicable to any chip-based spectrometer utilizing a single input and single output. This substantially expands the utility and scope of chip-based spectrometers for practical sensing applications.
\end{abstract}

\maketitle

\date{\today}

\section{Introduction}
There is substantial interest in integrating optical sensing systems using integrated photonics, given the potential benefits in size, weight, power, and robustness \cite{hashemi2022review, rank2022miniaturizing, dell2023miniaturization, yang2021miniaturization}. Optical spectrometers serve as one area of particular focus, with numerous designs in recent years utilizing the unique capabilities of single-mode waveguides to demonstrate impressive performance in a variety of spectrometer architectures (Fourier transform spectrometers, photonic molecules, reconfigurable photonic circuits, among many others) \cite{souza2018fourier, li2021chip, yang2021miniaturization, li2021integrated, yao2023broadband,xu2023breaking,yao2023integrated,yao2024chip,johnson2025interferometric,yao2026optical}. However, the use of integrated photonics based on single-mode waveguides introduces a critical limitation: conservation of radiance (which follows directly from the second law of thermodynamics) dictates that only a single spatial mode from an incoming light beam can be coupled on-chip \cite{stokes1994coupling}. As such, most demonstrations of on-chip spectrometers only measure light sources that are already present in a single-mode optical fiber \cite{yao2023broadband,yao2023integrated,li2021chip,li2021integrated,souza2018fourier,johnson2025interferometric, xu2023breaking, yang2021miniaturization}. This presents a serious and often overlooked challenge for the use of integrated spectrometers in practical applications, as a great proportion of practical spectroscopic sensing applications require interrogation of spatially incoherent sources or diffuse scattering processes.

\begin{figure}
    \centering
    \includegraphics[width=\linewidth]{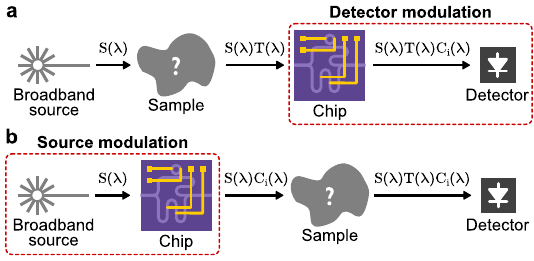}
    \caption{a) Chip-based spectroscopy typically combines a reconfigurable chip and detector to collect light and measure its spectrum. b) In spectroscopy applications performing measurements of linear, scalar phenomena, placing the chip before the sample yields the same signal on the detector. This rearrangement from detector modulation to source modulation yields numerous advantages in system throughput, robustness, and flexibility.}
    \label{fig:introduction}
\end{figure}

In this work, we show that in many ``active'' spectroscopy applications (i.e., in which the sample illumination is under the experimenter's control), the system can be rearranged to place the spectrometer chip before the sample (Fig. \ref{fig:introduction}). Another interpretation of this rearrangement is the use of the spectrometer chip to create a spectrally modulated light source instead of a spectrally modulated light detector. This rearrangement allows large-area photodetectors to be used to collect light after interaction with the sample, whereas traditional detector-modulation requires collected light to be coupled into the spectrometer chip's single-mode waveguide. For applications where this rearrangement is possible, this simple change improves by several orders of magnitude the alignment tolerance of the system and/or the maximum possible optical throughput. Furthermore, we show that use of a chip-based spectrometer in the source-side configuration naturally enables hyperspectral imaging simply by replacing the large-area photodetector with a detector array --- here permitted because the experiment at the detection side is completely off-chip. We experimentally demonstrate this hyperspectral imaging capability using a simple integrated photonic Fourier transform spectrometer.

\section{Interchangeability of detector-modulated and source-modulated multiplex spectroscopy}\label{sect:allowed}

While early integrated photonic spectrometers typically featured grating-like structures with many outputs \cite{goldman1990miniaturized, madsen1998planar, kodate2008compact}, the major advances in past years have been associated with a shift towards single-input-single-output systems utilizing time domain modulation \cite{yao2023broadband,yao2024chip,yao2023integrated,yao2026optical,li2021chip,li2021integrated,souza2018fourier,johnson2025interferometric, xu2023breaking}. Despite the surge in popularity of such systems in the past decade, these systems have roots in the spectroscopy methods explored by Fellgett as early as 1949, which he later coined as ``multiplex'' methods \cite{fellgett1967conclusions}.

Fundamentally, these systems require a reconfigurable spectral filter (e.g., here implemented using the integrated photonic chip) which can be programmed to have a variety of spectral transmissions $C_i(\lambda)$. When the chip is illuminated with an unknown spectrum $S(\lambda)$ [W/nm], the total power $P_i$ [W] measured by an ideal photodetector following the chip for the $i^{\text{th}}$ configuration of the chip  is simply 
\begin{equation}
    P_i=\int S(\lambda)C_i(\lambda)d\lambda.
\end{equation}
The unknown spectrum $S(\lambda)$ can be extracted from the set of measurements $P_i$, provided all of $C_i(\lambda)$ are known (obtained through calibration) and have sufficient orthogonality/conditioning.

Of course, in many spectroscopy applications, the spectrum of interest is not that of a light emitter but rather the spectrum of light transmitted or scattered from a specimen (with transmission $T(\lambda)$ in Fig. \ref{fig:introduction}). When such measurements are performed using grating spectrographs, the nature of the spectrograph as an instrument which receives light fundamentally requires that the spectrograph collect light after it interacts with the sample. However, in the more general class of \textit{spectrometers} (particularly those which perform swept measurements over a period of time), this requirement is lifted. Indeed, spectrometers which place the sample after the spectrally selective element have been utilized for over a century. A notable example is the Beckman DU spectrophotometer (first released in 1941), a widely used instrument which placed its spectrally sensitive element (a prism-based monochromator) before the sample \cite{beckmanSpectrometer}. It is commonly understood that monochromators can be used to measure the spectrum of a sample by scanning the wavelength of a monochromatic beam incident on the sample (and collecting the entire scattered light). The same principle is the basis of tunable laser spectroscopy.

Despite the common use of monochromators for source-side spectral modulation, it may not be immediately obvious that source-modulation remains valid for multiplex spectrometers which feature non-trivial basis functions (i.e., $C_i(\lambda)\neq \delta(\lambda-\lambda_i)$) and computational reconstruction. Taking a simplified case (which ignores the approximately wavelength-independent coupling efficiencies between light source, sample, chip, and detector), we may write the optical power seen by the final photodiode for the detector- and source-modulated cases as 
\begin{equation}\label{eq:commutative}
    P_i=\int S(\lambda)T(\lambda)C_i(\lambda)d\lambda = \int S(\lambda)C_i(\lambda)T(\lambda)d\lambda.
\end{equation}
In other words, as the measurement setup is a linear, scalar system, the operations performed by the sample and the chip commute, so their order has no impact on the behavior of the measured power as a function of the filter state $C_i$. The order does, however, impact the total efficiency of the system, which is discussed in Section \ref{sect:advantages}.

While the requirement of a linear, scalar system is inclusive of a broad class of spectroscopic techniques, there are also notable exceptions which are either nonlinear (e.g., fluorescence and Raman scattering) or non-scalar (e.g., polarization-dependent processes). Consequently, the results obtained with source modulation and detector modulation in those cases are fundamentally different. In these contexts, the source and detector modulation distinction is commonly understood: the difference between excitation and emission spectra in fluorescence spectroscopy \cite{li2020new} or the difference between polarization generators and polarization analyzers as used in Mueller matrix polarimetry \cite{rubin2022polarization, azzam2016stokes}.

Despite the generality of source-modulated spectroscopy, we contend that essentially no works use chip-based multiplex spectrometers in this source-modulated arrangement. The only exceptions (to our knowledge) are two recent works by Yao et al. demonstrating two particular novel on-chip spectrometer designs \cite{yao2024chip, yao2026optical}. In some demonstrations in these works, a system design which places the spectrometer chip before the sample is utilized, in the same manner as is shown in Fig. \ref{fig:introduction}b. However, this system design choice and its tremendous significance to system throughput are not discussed in detail in either of these works. In the next section, we discuss the advantages of source modulation in the case of chip-based spectroscopy, where the basis/multiplex function is implemented using single-mode waveguides.

\begin{figure*}[ht!]
    \centering
    \includegraphics[width=\linewidth]{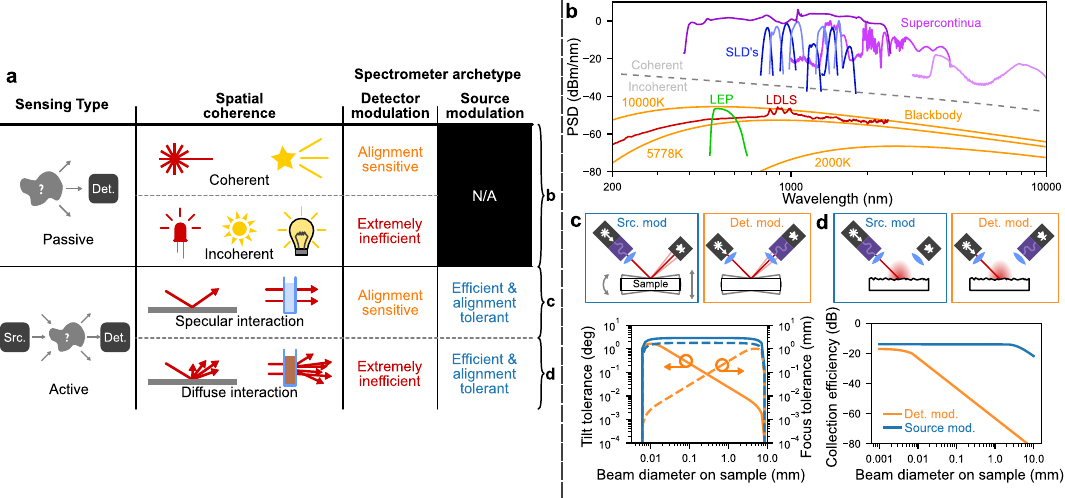}
    \caption{a) Comparison of the thermodynamically possible throughput for detector modulation and source modulation in a variety of application scenarios. b) Single-mode-available power for a variety of commercially available broadband sources. SLD, superluminescent diode; LEP, laser excited phosphor; LDLS, laser driven (plasma) light source. c) Comparison of the alignment sensitivity for source modulation and detector modulation in a representative example of the specular interaction case. d) Comparison of the maximum possible collection efficiency in the diffuse interaction case. Further details regarding the calculations and assumptions underlying b--d can be found in Supplemental Sections S1--S3.} 
    \label{fig:comparison}
\end{figure*}
    
\section{Source-modulation advantages}\label{sect:advantages}
\subsection{Impact of light source on maximum chip-available power}

To begin, we distinguish ``passive'' sensing systems (in which light is received from an uncontrolled emitter in the environment) from ``active'' sensing (in which both the light emitter and detector are part of the spectroscopy system) (Fig. \ref{fig:comparison}a). By definition, only detector-modulated systems may perform passive spectroscopy; this is one fundamental limitation of source-modulated spectroscopy as proposed here.

For both active and passive chip-based spectroscopy systems, the maximum available light that may ultimately be detected is dictated entirely by the spectral radiance of the source which originally emitted the light (due to conservation of radiance). Interactions with the sample, environment, or spectroscopy system can only reduce the power on the final detector below this theoretical maximum. For this discussion, the most convenient way to represent this maximum is as the spectral flux from the source that may be coupled into a single spatial mode. In Fig. \ref{fig:comparison}b, we plot this maximum for a variety of common broadband light sources (see Supplemental Section S1 for more information regarding the data sources and calculations performed).

It is clear from Fig. \ref{fig:comparison}b that the single-mode-available spectral flux from spatially incoherent sources (even those which are internally pumped by a spatially coherent laser) is extremely low, on the order of 5--50 nW/nm. We re-emphasize here that this limit generally does not increase when the overall power of the light source is increased, as such changes for spatially incoherent sources are almost always associated with an increase in emitter area rather than increase in spectral radiance. The extremely poor coupling efficiency of light from spatially incoherent sources is a critical practical limitation of \textit{all possible} chip-based spectroscopy techniques. While the entrance slit of a traditional spectrograph may be opened to increase the system throughput (necessarily sacrificing spectral resolution in the process), single-mode waveguides on spectrometer chips may only accept at most the diffraction-limited \'etendue of $\lambda^2$. As such, detector-side chip-based spectroscopy systems designed to measure spatially incoherent sources are possible, but face severe inherent tradeoffs in terms of signal-to-noise ratio.

Meanwhile, if the light originates from spatially coherent sources, Fig. \ref{fig:comparison}b indicates that a 30--40 dB improvement in signal is \textit{possible}. For chip-based, detector-modulated spectrometers, however, there are two important additional requirements: first, that the light undergoes only specular (non-diffusive) interactions before reaching the chip; second, that precise mode matching and alignment between the incoming beam and the chip's guided mode is maintained. If either of these is violated, the amount of signal coupled into the chip rapidly deteriorates. In the following section, we quantify these limitations in the case of active spectroscopy systems illuminated by spatially coherent sources.

\subsection{Source- versus detector- modulation in active spectroscopy systems}

In active spectroscopy systems utilizing spatially coherent sources, both source- and detector-modulated systems illuminate the sample with a spatially coherent beam (the source-modulated case merely passes the beam through the chip first). As such, the critical distinction between these systems lies in the detection: the source-side system may use a large-area photodetector capable of accepting a very large number of spatial modes (a high-\'etendue beam), while the detector-modulated system is limited to just a single spatial mode (the diffraction-limited \'etendue of $\lambda^2$).

If the interaction with the sample to be measured is a specular reflection or transparent transmission (Fig. \ref{fig:comparison}a, third row), the single-mode nature of the beam is preserved, and 100 percent transmission is thermodynamically possible in both source- and detector-side cases. However, after the beam interacts with the sample, the alignment in the detector-side case is extremely critical. Fig. \ref{fig:comparison}c shows a representative example (taken at a wavelength of 1550 nm) illustrating the sensitivity of the two cases to misalignment when interacting with a reflective sample. Plotted is the tolerance of the system to angular and positional misalignments of the sample (specifically, how much the sample can be misaligned before the system transmission falls to 50 percent --- see Supplemental Section S2 for more details). In this example, the source-modulated method simply collects reflected light using a bare 3 mm diameter photodiode, whereas the detector-modulated case uses collection optics to mode-match the beam to the waveguide mode. The source-modulated method enjoys large alignment tolerances for a wide variety of beam configurations. Meanwhile, the beam optics of the detector-modulated method create an unavoidable tradeoff between a system that is highly sensitive to positional shifts of the sample (when small beam waists are used) and one that is highly sensitive to tilt (when large beam waists are used). Both cases reach zero alignment tolerance on both limits of the x-axis, when the beam either overfills the photodiode or the collection optics (either due to high divergence or a very large beam waist).

We note here that the same alignment sensitivity technically also exists in the source-side case, but between the source and the chip instead. However, a source-side system may simply permanently align and package the chip and light source as a single unit used to illuminate any sample. Meanwhile, the detector-modulated case cannot benefit from such permanent alignment, as the alignment-sensitive region of the system (between the source and chip) is where the various samples to be measured are placed. This presents a substantial practical difference between the methods, even if the theoretical maximum throughput is identical.

The more typical case in which the sample is \emph{diffusely} scattering is even more problematic for a detector-modulated architecture: light leaving the sample becomes spatially incoherent, re-introducing the issue of large and thermodynamically unavoidable losses when attempting to couple light on-chip after the sample (Fig. \ref{fig:comparison}a, bottom row). The extent to which this impacts collection efficiency depends on the beam diameter on the sample. Fig. \ref{fig:comparison}d illustrates this for a simple scenario where scattered light is collected by a 1:1 imaging system (numerical aperture = 0.2, $\lambda$ = 1550 nm, further details in Supplemental Section S3). When the light is focused to a diffraction limited spot on the sample, the two methods become equal --- this is equivalent to the case in Fig. \ref{fig:comparison}c with all the same alignment sensitivity tradeoffs. But if a larger spot size is used to illuminate the sample (much more conducive to practical implementations), the efficiency of the detector-modulated method falls rapidly, while the source-modulated power remains constant (up until very large beam sizes where the image of the illuminated area overfills the size of the detector). The advantage of source-modulated spectroscopy exceeds 40 dB for reasonable spot sizes of 1 mm (or larger).

The throughput and alignment sensitivity analyses discussed here have used specific examples for the system geometry, wavelength, and NA, but these advantages of source-modulated systems are fundamental and vary little with the specific system parameters. In Supplemental Section S4, we perform spectral measurements over a wide wavelength range of 1300--1700 nm on various samples using a chip-based spectrometer and large-area single detector to demonstrate the simplest realization of source-modulated spectroscopy. However, Yao et al. have previously demonstrated this capability with superior spectrometer performance and on a greater variety of samples \cite{yao2024chip, yao2026optical}. As such, in the following section, we experimentally demonstrate the ability of chip-based, source-modulated spectroscopy systems to perform widefield hyperspectral imaging. This capability is realized simply by replacing the large-area photodetector after the sample with an image sensor (along with suitable imaging optics, Fig. \ref{fig:powders}a). This capability is entirely unique to source-modulated spectroscopy, and to our knowledge has not been previously demonstrated. Importantly, we note that the sensing demonstrations which follow would remain categorically impossible in more typical detector-modulated architectures in which the chip is placed after the sample.

\section{Chip-based hyperspectral imaging}

For the experimental demonstrations here, we use a thermally tuned silicon photonic Fourier transform spectrometer (FTS) to modulate the broadband light emitted by a superluminescent diode (SLD; Thorlabs S5FC1005S). However, we emphasize that the hyperspectral imaging capabilities demonstrated here are generally applicable to any spectrometer chip that has a single input and single output. The FTS consists of a balanced Mach-Zehnder interferometer with 3 cm long spiral waveguides in each arm that can be separately tuned using integrated heaters. The FTS chip is compatible with operation over very wide wavelength ranges (see Supplemental Section S4 for demonstrations over the 1300--1700 nm wavelength range), but is demonstrated here in the 1500--1600 nm range due to the limited bandwidth of the superluminescent diode. Further details regarding the design of this spectrometer chip can be found in a previous work \cite{johnson2025interferometric}.

\begin{figure}[ht!]
    \centering
    \includegraphics{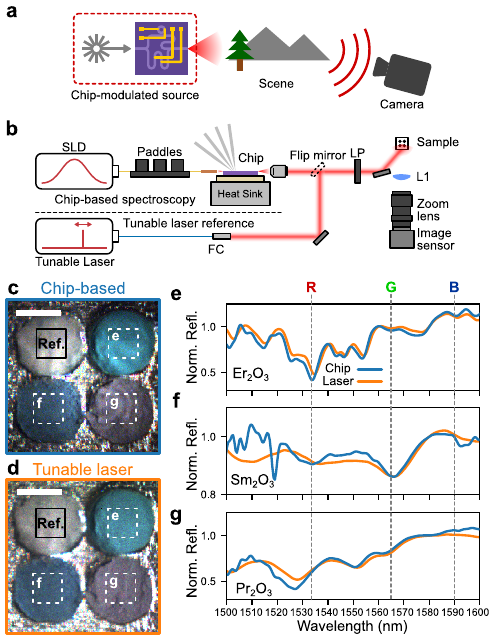}
    \caption{a) Conceptual illustration of chip-based hyperspectral imaging concept. b) Experimental setup. SLD, superluminescent diode; FC, fiber collimator; LP, linear polarizer; L1, f = 100 mm lens. c) Hyperspectral image (of various diffusely scattering powders in circular sample wells) for the chip-based spectrometer and d) reference hyperspectral image utilizing tunable laser. e--g) Spectra extracted from the chip-based and tunable laser hyperspectral images in three locations indicated in c). The `R', `G', and `B' labels indicate the wavelengths used to color code the RGB images in c) and d). Scale bars in c--d (top left) are 2 mm.}
    \label{fig:powders}
\end{figure}

Fig. \ref{fig:powders}b shows the experimental setup used to demonstrate hyperspectral imaging. Hyperspectral images of the sample are obtained by collecting images of a sample illuminated either with chip-modulated SLD light or with a tunable laser (to collect reference measurements for comparison). In both cases, a short wave infrared camera (NIT WiDy SenS 640v-ST) records a series of image frames as the light source is continuously tuned. The resulting series of images in the tunable laser case directly yields a hyperspectral image stack in which each slice represents the behavior of the scene at a given wavelength. For the data collected with chip-based illumination, a nonuniform discrete Fourier transform (NUDFT) is used to extract a hyperspectral image stack from the raw data. This reconstruction process is identical to the method described in detail in a previous work \cite{johnson2025interferometric}, but simply applied to every pixel in the image instead of to a single power measurement from a photodetector. Further information regarding the use of the NUDFT method in this work can be found in Supplemental Sections S4 and S5. For a dataset of 1106 images with a 450 $\times$ 450 pixel resolution, the runtime of the reconstruction is approximately 10--30 seconds on a standard desktop computer CPU (AMD Ryzen 3 3200G).

To showcase the hyperspectral imaging capability, a sample was prepared consisting of an aluminum block with four drilled holes, each filled with a different powder. One hole was filled with MgCO$_3$ for use as a wavelength-independent (``blank'') reference. The remaining three holes were filled with different rare earth oxides (erbium, samarium, and praseodymium), which exhibit distinct spectral features in the 1500--1600 nm wavelength range accessible by the spectrometer \cite{white1967diffuse}. To view the hyperspectral data, false color images (Fig. \ref{fig:powders}c,d) were generated by assigning image data corresponding to the 1535, 1565, and 1590 nm wavelengths to red, green, and blue channels of an RGB image. The image yielded from the chip-based hyperspectral system is nearly indistinguishable from the tunable-laser based system. Minor differences are visible due to the different spatial profiles of the beams from the two different illumination systems.

Figs. \ref{fig:powders}e--g plot spectra from various locations in the two different hyperspectral images (corresponding to the three different rare earth oxides), from which the spectral reconstruction accuracy of the spectrometer chip can be more thoroughly assessed. These spectra are averages over the dashed regions indicated in Figs. \ref{fig:powders}c--d. Broadly, the chip-based spectra show great agreement with the tunable-laser spectra, particularly in Figs. \ref{fig:powders}e and g. While Fig. \ref{fig:powders}f shows good agreement for wavelengths above 1530 nm, there is high noise at shorter wavelengths. This is due to poor signal-to-noise ratio in the raw data, attributable to high insertion loss of this particular spectrometer chip ($>$20 dB) as well as to the spectral profile of the SLD light source used for the chip-based measurements. This SLD source peaks in spectral flux at 1550 nm but is not particularly broadband, falling by over 20 dB at the edges of the reconstructed bandwidth. Supplemental Section S5 provides plots illustrating this, as well as further details on the data processing used for these results.

To further illustrate the applicability and generality of chip-based hyperspectral imaging, we also use the same system to perform widefield spatial thickness mapping of transparent films (Fig. \ref{fig:thin_film}). With some simplifying assumptions (see Supplemental Section S6), reflection from a thin film imparts spectral fringes on the incident light with a period (measured in the optical frequency domain) of
\begin{equation}\label{eq:thin_film}
    \Delta \nu_\text{FSR} = \frac{c}{2nt \cos(\theta)}
\end{equation}
where $n$ is the refractive index, $t$ is the thickness, and $\theta$ is the angle of incidence (measured \emph{inside} the thin film). After measuring reflectance data from such thin films (Fig. \ref{fig:thin_film}d), taking an appropriately scaled FFT yields a plot where sharp peaks indicate weak Fabry--P\'erot resonances with a given film thickness (Fig. \ref{fig:thin_film}e). The scaling of the FFT is performed using Eq. \ref{eq:thin_film}, along with the known parameters of $n=1.51$ and $\theta = 26$ degrees (41 degrees in air). When complete hyperspectral image data is available, a similar procedure can be performed by taking the FFT of hyperspectral image data along the spectral dimension. Supplemental Section S6 contains more details on the data processing for this measurement technique. We note that this technique is a highly simplified relative of spectroscopic ellipsometry, which is in principle possible with this system (with the addition of suitable polarization optics) but is not performed here for simplicity. Due to the interferometric nature of the FTS on-chip spectrometer architecture we use in this work, the raw data collected using this method also has similarities to that of white light interferometry.

In Fig. \ref{fig:thin_film}, a microscope coverslip covered partially with two overlapping pieces of different transparent tape is used as a test sample (Fig. \ref{fig:thin_film}a). In regions where the piece(s) of tape make optical contact with the slide and each other, they increase the optical thickness of the sample, producing height variations not visible in single-wavelength images (Fig. \ref{fig:thin_film}b--c) but extractable using spectral measurements by our chip-based system. Throughout Fig. \ref{fig:thin_film}, the results obtained using the chip-based measurement system agree extremely well with the tunable laser system. The thickness maps in Figs. \ref{fig:thin_film}f--g appear virtually identical between the two methods, with fine details visible throughout the images. The retrieved thickness measurements in Figs. \ref{fig:thin_film}h--k also align extremely well. The only visible deviation between the two methods is in Fig. \ref{fig:thin_film}d, where a slight shift is visible between spectra collected using the two methods. This shift is attributable to slight deviations in the incident angle of the illumination beam between the two measurements, which introduce small phase shifts to the spectral fringes. Such deviations do not substantially impact the extracted results.
        
\begin{figure}[ht!]
    \centering
    \includegraphics{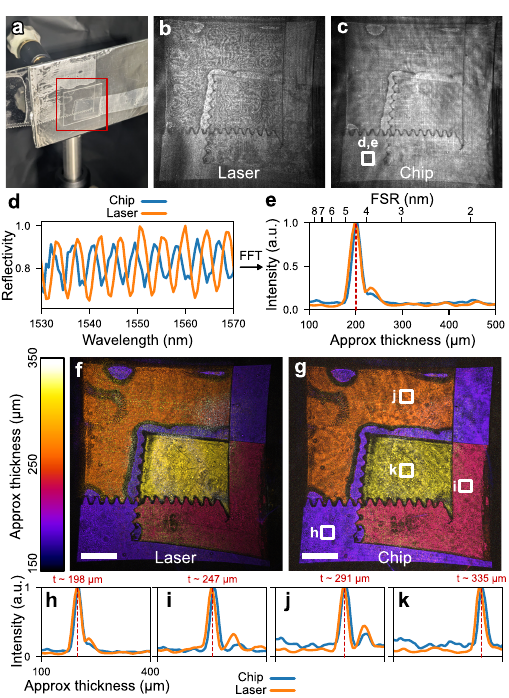}
    \caption{Use of hyperspectral imaging system for thickness measurement of transparent films. a) Photograph of the sample under test, consisting of an aluminum backing, a glass coverslip, and two overlapping strips of transparent tape with different thicknesses. b) Single frame of raw data from laser measurement and c) raw frame from chip-based measurement. d) Processed reflectivity spectra for the tunable laser and chip-based datasets for the region indicated in c). e) FFT of the spectra in d). The sharp peak indicates the FSR of a Fabry--P\'erot resonance which enables an estimate of the sample thickness. f) Spatial variations in sample thickness obtained by applying the previous technique to hyperspectral image data from the tunable laser and color-coding the result. g) Thickness map obtained using a chip-based hyperspectral measurement. h--k) Plots similar to that of e) indicating the thickness measured in multiple different locations (indicated in g)). Scale bars in f--g (bottom left) are 5 mm.}
    \label{fig:thin_film}
\end{figure}

\section{Conclusion}
The clear distinction between source and detector modulation discussed in this work is a critical dichotomy that (to our knowledge) is almost entirely absent from the current chip-based spectroscopy literature. Once this distinction is clearly defined, we believe the throughput and alignment sensitivity advantages of source-modulated spectroscopy become quite straightforward and intuitive: it is simply much easier to measure light with a large-area photodetector than through a single-mode waveguide. This intuition holds up to closer scrutiny in the analyses performed in Section \ref{sect:advantages} and in Supplemental Sections S2--S3. That being said, there are still important exceptions to the source-modulation advantage presented here. Passive spectroscopy is the largest such category, where source-modulation is impossible by definition. Another arises in situations where no spatially coherent light source is available with the required properties (e.g., wavelength range). In these situations, use of a spatially incoherent source is required, and the throughput differences between source and detector modulation are minor and situation-specific; both cases suffer from extremely weak signals falling on the final detector. Nevertheless, in those cases where source modulation is possible, the advantages are substantial: much greater alignment tolerances, substantially higher throughput, and the ability to easily perform widefield hyperspectral imaging.

We believe the simple distinction presented here will substantially expand the ability for on-chip spectrometers to be implemented in practical applications. Source-modulated spectroscopy is applicable to any single-input-single-output chip intended for spectroscopy, which encompasses a large proportion of chip-based spectrometer designs in literature \cite{yao2023broadband,yao2024chip,yao2023integrated,yao2026optical,li2021chip,li2021integrated,souza2018fourier,johnson2025interferometric, xu2023breaking, yang2021miniaturization}. Given this large body of work showcasing mature designs, we conclude by noting that the main remaining technical hurdle to widespread chip-based spectroscopy systems is not in the spectral modulation chip, but rather in the availability of miniaturizable, spatially coherent, broadband light sources in application-relevant wavelength ranges. Only two classes of broadband, spatially coherent light sources exist currently: superluminescent diodes and supercontinuum sources (Fig. \ref{fig:comparison}b). The relatively narrow spectra of superluminescent diodes typically means several sources must be combined to yield wavelength coverage suitable for practical applications \cite{yao2024chip}, and the availability of sources is mostly limited to the 800--1600 nm wavelength range. Supercontinuum sources meet all the spectral requirements for practical applications but are presently available only as large, high power, tabletop laboratory instruments, though substantial progress is being made towards miniaturizable solutions \cite{qiu2026high}. If future advancements in technology do ultimately yield appropriate light sources, the widely sought-after vision of high-performance, miniaturized, widely available spectroscopy systems may finally be realized, yielding potentially significant impacts across engineering, chemistry, medicine, and other areas.

\section{Funding} This work was supported by the National Aeronautics and Space Administration (80NSSC24K1476).

\section{Disclosures} The authors declare no conflicts of interest.

\section{Data availability} The data and code underlying the results presented in this work are available from the authors upon reasonable request.

\section{Supplementary information sections}
\begin{enumerate}
    \item Details regarding light source spectral radiance comparison
    \item Alignment sensitivity analysis
    \item Diffuse scattering throughput analysis
    \item Single-pixel spectral measurements and overview of spectral extraction method
    \item Chip-based hyperspectral image data processing
    \item Thin film thickness measurement technique
    
\end{enumerate}
\bibliographystyle{ieeetr}
\bibliography{main}

@article{stokes1994coupling,
  title={Coupling light from incoherent sources to optical waveguides},
  author={Stokes, Loren F},
  journal={IEEE Circuits and Devices Magazine},
  volume={10},
  number={1},
  pages={46--47},
  year={1994},
  publisher={IEEE}
}

@article{johnson2025interferometric,
author = {Karl Johnson and Vladimir Fedorov and Dmitrii Belogolovskii and Andrew Grieco and Noah A. Rubin and Yeshaiahu Fainman},
journal = {Optica},
number = {1},
pages = {1--10},
publisher = {Optica Publishing Group},
title = {Interferometric modal splitting enables broadband, dual-polarization on-chip spectroscopy},
volume = {13},
month = {Jan},
year = {2026},
url = {https://opg.optica.org/optica/abstract.cfm?URI=optica-13-1-1},
doi = {10.1364/OPTICA.577600},
}

@article{fellgett1967conclusions,
  title={Conclusions on multiplex methods},
  author={Fellgett, P},
  journal={Le Journal de Physique Colloques},
  volume={28},
  number={C2},
  pages={C2--165},
  year={1967}
}

@Misc{beckmanSpectrometer,
author={{Beckman Instruments, Inc.}},
title={{The Beckman Photoelectric Spectrophotometer}},
year={1941},
month={May},
day={20},
volume={Beckman Historical Collection, Box 17, Folder 17},
note={Courtesy of Science History Institute.},
url={https://digital.sciencehistory.org/works/6q182k88v},
language={English}
}

@article{yao2024chip,
  title={Chip-scale sensor for spectroscopic metrology},
  author={Yao, Chunhui and Zhang, Wanlu and Bao, Peng and Ma, Jie and Zhuo, Wei and Chen, Minjia and Shi, Zhitian and Zhou, Jingwen and Ye, Yuxiao and Ming, Liang and others},
  journal={Nature Communications},
  volume={15},
  number={1},
  pages={10305},
  year={2024},
  publisher={Nature Publishing Group UK, London}
}

@article{yao2026optical,
  title={Optical convolutional spectrometer},
  author={Yao, Chunhui and Ma, Jie and Wang, Ningning and Bao, Peng and Zhuo, Wei and Zhang, Tao and Zhang, Wanlu and Xu, Kangning and Yan, Ting and Ming, Liang and others},
  journal={Nature Photonics},
  pages={1--9},
  year={2026},
  publisher={Nature Publishing Group UK, London}
}

@article{li2021chip,
  title={On-chip spectrometers using stratified waveguide filters},
  author={Li, Ang and Fainman, Yeshaiahu},
  journal={Nature communications},
  volume={12},
  number={1},
  pages={2704},
  year={2021},
  publisher={Nature Publishing Group UK, London}
}

@article{li2021integrated,
  title={Integrated silicon Fourier transform spectrometer with broad bandwidth and ultra-high resolution},
  author={Li, Ang and Fainman, Yeshaiahu},
  journal={Laser \& Photonics Reviews},
  volume={15},
  number={4},
  pages={2000358},
  year={2021},
  publisher={Wiley Online Library}
}

@article{souza2018fourier,
  title={Fourier transform spectrometer on silicon with thermo-optic non-linearity and dispersion correction},
  author={Souza, Mario CMM and Grieco, Andrew and Frateschi, Newton C and Fainman, Yeshaiahu},
  journal={Nature communications},
  volume={9},
  number={1},
  pages={665},
  year={2018},
  publisher={Nature Publishing Group UK, London}
}

@article{yao2023broadband,
  title={Broadband picometer-scale resolution on-chip spectrometer with reconfigurable photonics},
  author={Yao, Chunhui and Chen, Minjia and Yan, Ting and Ming, Liang and Cheng, Qixiang and Penty, Richard},
  journal={Light: Science \& Applications},
  volume={12},
  number={1},
  pages={156},
  year={2023},
  publisher={Nature Publishing Group UK, London}
}

@article{yao2023integrated,
  title={Integrated reconstructive spectrometer with programmable photonic circuits},
  author={Yao, Chunhui and Xu, Kangning and Zhang, Wanlu and Chen, Minjia and Cheng, Qixiang and Penty, Richard},
  journal={Nature communications},
  volume={14},
  number={1},
  pages={6376},
  year={2023},
  publisher={Nature Publishing Group UK, London}
}

@article{xu2023breaking,
  title={Breaking the resolution-bandwidth limit of chip-scale spectrometry by harnessing a dispersion-engineered photonic molecule},
  author={Xu, Hongnan and Qin, Yue and Hu, Gaolei and Tsang, Hon Ki},
  journal={Light: Science \& Applications},
  volume={12},
  number={1},
  pages={64},
  year={2023},
  publisher={Nature Publishing Group UK, London}
}

@article{yang2021miniaturization,
  title={Miniaturization of optical spectrometers},
  author={Yang, Zongyin and Albrow-Owen, Tom and Cai, Weiwei and Hasan, Tawfique},
  journal={Science},
  volume={371},
  number={6528},
  pages={eabe0722},
  year={2021},
  publisher={American Association for the Advancement of Science}
}

@article{white1967diffuse,
  title={Diffuse-reflectance spectra of rare-earth oxides},
  author={White, William B},
  journal={Applied Spectroscopy},
  volume={21},
  number={3},
  pages={167--171},
  year={1967},
  publisher={OSA}
}

@article{qiu2026high,
  title={High-pulse-energy integrated mode-locked laser using a Mamyshev oscillator},
  author={Qiu, Zheru and Yang, Xuan and Li, Xurong and Hu, Jianqi and Liu, Zhongshu and Zhang, Yichi and Ji, Xinru and Sun, Jiale and Lihachev, Grigory and Li, Zihan and others},
  journal={Nature},
  volume={654},
  number={8117},
  pages={57--63},
  year={2026},
  publisher={Nature Publishing Group}
}

@article{goldman1990miniaturized,
  title={Miniaturized spectrometer employing planar waveguides and grating couplers for chemical analysis},
  author={Goldman, Don S and White, PL and Anheier, NC},
  journal={Applied optics},
  volume={29},
  number={31},
  pages={4583--4589},
  year={1990},
  publisher={Optical Society of America}
}

@article{madsen1998planar,
  title={Planar waveguide optical spectrum analyzer using a UV-induced grating},
  author={Madsen, CK and Wagener, J and Strasser, TA and Muehlner, D and Milbrodt, MA and Laskowski, EJ and DeMarco, J},
  journal={IEEE Journal of selected topics in quantum electronics},
  volume={4},
  number={6},
  pages={925--929},
  year={1998},
  publisher={IEEE}
}

@article{kodate2008compact,
  title={Compact spectroscopic sensor using an arrayed waveguide grating},
  author={Kodate, K and Komai, Y},
  journal={Journal of Optics A: Pure and Applied Optics},
  volume={10},
  number={4},
  pages={044011},
  year={2008}
}

@article{li2020new,
  title={New advances in fluorescence excitation-emission matrix spectroscopy for the characterization of dissolved organic matter in drinking water treatment: A review},
  author={Li, Lei and Wang, Yang and Zhang, Wenjun and Yu, Shuili and Wang, Xianyun and Gao, Naiyun},
  journal={Chemical Engineering Journal},
  volume={381},
  pages={122676},
  year={2020},
  publisher={Elsevier}
}

@article{rubin2022polarization,
  title={Polarization in diffractive optics and metasurfaces},
  author={Rubin, Noah A and Shi, Zhujun and Capasso, Federico},
  journal={Advances in Optics and Photonics},
  volume={13},
  number={4},
  pages={836--970},
  year={2021},
  publisher={Optical Society of America}
}

@article{azzam2016stokes,
  title={Stokes-vector and Mueller-matrix polarimetry},
  author={Azzam, Rasheed MA},
  journal={Journal of the Optical Society of America A},
  volume={33},
  number={7},
  pages={1396--1408},
  year={2016},
  publisher={Optical Society of America}
}

@inproceedings{hashemi2022review,
  title={A review of silicon photonics LiDAR},
  author={Hashemi, Hossein},
  booktitle={2022 IEEE Custom Integrated Circuits Conference (CICC)},
  pages={1--8},
  year={2022},
  organization={IEEE}
}

@article{rank2022miniaturizing,
  title={Miniaturizing optical coherence tomography},
  author={Rank, Elisabet A and Agneter, Anja and Schmoll, Tilman and Leitgeb, Rainer A and Drexler, Wolfgang},
  journal={Translational Biophotonics},
  volume={4},
  number={1-2},
  pages={e202100007},
  year={2022},
  publisher={Wiley Online Library}
}

@article{dell2023miniaturization,
  title={Miniaturization of interferometric optical gyroscopes: A review},
  author={Dell’Olio, Francesco and Natale, Teresa and Wang, Yen-Chieh and Hung, Yung-Jr},
  journal={IEEE Sensors Journal},
  volume={23},
  number={24},
  pages={29948--29968},
  year={2023},
  publisher={IEEE}
}

\end{document}